\documentclass[aps,prd,reprint,superscriptaddress,longbibliography,nofootinbib]{revtex4-2}

\usepackage[utf8]{inputenc}
\usepackage[T1]{fontenc}
\usepackage{amsmath}
\usepackage{newtxtext,newtxmath}
\usepackage{bm}
\usepackage{graphicx}
\usepackage{xcolor}
\usepackage[colorlinks=true,linkcolor=blue!70!black,citecolor=blue!70!black,urlcolor=blue!70!black]{hyperref}
\usepackage{orcidlink}

\graphicspath{{figures/}}

\newcommand{\dd}{\mathrm{d}}
\newcommand{\ii}{\mathrm{i}}
\newcommand{\ee}{\mathrm{e}}
\newcommand{\sgn}{\operatorname{sgn}}

\begin{document}

\title{Dynamical quantum phase transitions in cosmological fermion production:
A no-go theorem for monotonic expansion}

\author{Sardor Murodov\orcidlink{0000-0003-2360-4475}}
\email{Contact author: s.murodov@newuu.uz}
\affiliation{New Uzbekistan University, Movarounnahr Street 1, Tashkent 100000, Uzbekistan}
%\affiliation{Institute of Fundamental and Applied Research, National Research University TIIAME, Kori Niyoziy 39, Tashkent 100000, Uzbekistan}
%\affiliation{Tashkent State Technical University, Tashkent 100095, Uzbekistan}

\author{Javlon Rayimbaev\orcidlink{0000-0001-9293-1838}}
\email{javlon@astrin.uz}
\affiliation{Institute of Theoretical Physics, National University of Uzbekistan, Tashkent 100174, Uzbekistan}

\author{Bobomurat~Ahmedov\orcidlink{0000-0002-1232-610X}}
\email{ahmedov@astrin.uz}
%\affiliation{Institute of Theoretical Physics, National University of Uzbekistan, Tashkent 100174, Uzbekistan}
\affiliation{School of Physics, Harbin Institute of Technology, Harbin 150001, People’s Republic of China}

\date{\today}

\begin{abstract}
We investigate dynamical quantum phase transitions in a massive Dirac field in spatially flat Friedmann-Lema\^{\i}tre-Robertson-Walker spacetimes. In particular, we address the question of whether cosmological expansion alone can give rise to such transitions. Employing a geometric bound on the fermion occupation, we establish a no-go theorem for monotonic expansion and contraction. We show that, for a free Dirac field of constant mass initially in its vacuum, the Loschmidt amplitude cannot vanish at finite momentum, irrespective of the rate and total amount of expansion. For bouncing cosmologies, we derive a lower bound on the variation of the scale factor required for the occurrence of a transition. We demonstrate that this bound can be attained in a loitering universe, whereas the radiation-like bounces investigated here remain below the critical occupation. For periodically varying scale factors, we determine the domain of occurrence of the transitions and obtain an analytical estimate of the number of oscillations required at resonance. Furthermore, we show that spatial isotropy preserves the linear cusps of the return rate in higher dimensions. Our results establish a direct relation between the occurrence of dynamical quantum phase transitions and the nonmonotonic evolution of the cosmological background.
\end{abstract}

\maketitle

%======================================================================
\section{INTRODUCTION}
\label{sec:intro}

The creation of particles in an expanding universe has been studied extensively since the early work of Parker \cite{Parker1968,Parker1969,Parker1971}. In a spatially flat Friedmann-Lema\^{\i}tre-Robertson-Walker (FLRW) spacetime the evolution of a free massive Dirac field is particularly simple. Upon rescaling the spinor, the scale factor enters the Dirac equation only in the mass term \cite{Birrell1982,Parker2009}. Thus, for a given comoving momentum, the change of the scale factor determines the mixing of the positive- and negative-frequency solutions.

Of particular interest in cosmology is the abundance of the particles produced in this way \cite{Ford2021,Kolb2024}. Fermion production has been considered during and after inflation \cite{Chung2012,Adshead2015}, in the course of preheating \cite{Greene1999,Greene2000,Giudice1999,Peloso2000,Berges2011}, in oscillating backgrounds \cite{Ema2016} and in bouncing cosmologies \cite{Scardua2018}. For the question addressed here it is essential to retain the momentum dependence of the occupation. Indeed, two distributions giving rise to the same particle density may differ considerably in their maximal occupation.

Let us consider a universe which, after a period of expansion, becomes static. The state reached at the end of the expansion will in general differ from the vacuum of the final Hamiltonian. Of interest is then the overlap of this state with the state obtained by evolving it further in the static universe. In the thermodynamic limit the associated return rate may exhibit nonanalyticities at certain times. Such dynamical quantum phase transitions (DQPTs) were first investigated in the transverse-field Ising model \cite{Heyl2013,Heyl2018}.

Subsequent studies have addressed sudden changes of the Hamiltonian \cite{Karrasch2013,Andraschko2014,Vajna2014,Heyl2015,Jafari2019}, higher-dimensional systems \cite{Schmitt2015,Bhattacharya2017}, changes taking place during a finite time interval \cite{Sharma2016,Divakaran2016,Puskarov2016,Zamani2024,Zhang2025,Zhang2026} and periodic driving \cite{Yang2019,Zamani2020,Jafari2021,Jafari2022}. The transitions may be characterized by a dynamical topological order parameter \cite{Vajna2015,Budich2016,Huang2016}. Extensions to non-Hermitian systems have also been considered \cite{Jing2024,Jafari2026,Yavartanoo2026}. Experimental investigations range from trapped ions \cite{Jurcevic2017,Zhang2017} and ultracold atoms \cite{Flaschner2017} to superconducting qubits \cite{Guo2019}, photonic quantum walks \cite{Wang2019} and nuclear spins \cite{Nie2020}.

In the context of relativistic field theories, DQPTs have been studied in the massive Schwinger model \cite{Zache2019}, in quantum link models \cite{Huang2019} and in simulations of lattice gauge theories \cite{Mueller2023,Pomarico2026}. At the same time, there has been considerable interest in simulating the dynamics of fields in expanding spacetimes. Examples include fermions in optical lattices \cite{FulgadoClaudio2023,FulgadoClaudio2025} and Dirac materials \cite{TolosaSimeon2024}, digital simulations \cite{Gong2025} and studies of interacting field theories \cite{Ikeda2026,Budd2026}. Analogues of cosmological particle production have been realized for bosonic systems \cite{Eckel2018,Steinhauer2022,Viermann2022}.

Here we address the question of whether the expansion of the universe alone can give rise to a DQPT of the fermion field. For a real-time zero of the Loschmidt amplitude the two levels of at least one mode must be equally populated. The Pauli bound on the occupation does not exclude this possibility. In fact, the Bloch-vector description of fermion production \cite{BoonpanBloch2026} allows one to formulate a more restrictive bound which depends on the path followed by the instantaneous Hamiltonian. For this purpose we employ the quantum speed limit of Suzuki and Takahashi \cite{Suzuki2020}.

For a monotonic variation of the scale factor the length of this path is fixed by the two endpoint values. We shall see that the resulting bound excludes equal populations, even for an arbitrarily rapid expansion. When the universe first contracts and subsequently expands to its original size, the initial and final Hamiltonians coincide. In this case the total length of the path can be appreciable, and the phase acquired between contraction and expansion becomes important. We therefore consider two types of bounces and, finally, a sequence of oscillations of the scale factor.

In Sec.~\ref{sec:model} we present the mode equations and discuss the return rate. We derive the bound on the occupation in Sec.~\ref{sec:bound} and apply it to monotonic expansion in Sec.~\ref{sec:mono}. Sections~\ref{sec:bounce} and \ref{sec:osc} are devoted to bouncing and oscillating spacetimes, respectively. We discuss the results in Sec.~\ref{sec:disc} and present our conclusions in Sec.~\ref{sec:concl}. Appendixes~\ref{app:tanh} and \ref{app:bounce} contain the analytical solutions and Appendix~\ref{app:num} describes the numerical procedure. We use units with $\hbar=c=1$.

%======================================================================
\section{RETURN RATE OF A DIRAC FIELD AFTER EXPANSION}
\label{sec:model}

\subsection{Mode Hamiltonian}

We consider a free Dirac field of constant mass $m>0$ in a spatially flat FLRW spacetime with $d$ spatial dimensions,
\begin{equation}
\dd s^2=a^2(\eta)\left(\dd\eta^2-\dd\bm x^2\right),
\end{equation}
where $\eta$ denotes conformal time. Introducing the rescaled spinor $\chi$ via $\psi=a^{-d/2}\chi$, we obtain \cite{Birrell1982,Parker2009}
\begin{equation}
\ii\,\partial_\eta\chi=\left[-\ii\,\bm\alpha\cdot\nabla+\beta\,M(\eta)\right]\chi,\qquad M(\eta)=m\,a(\eta).
\end{equation}
In one spatial dimension the mode equation has two components. In three spatial dimensions the two helicities decouple, and a time-independent change of basis gives the same Hamiltonian for either helicity. In both cases we obtain
\begin{equation}
H_k(\eta)=k\,\sigma_x+M(\eta)\,\sigma_z=\omega_k(\eta)\,\hat{\bm d}_k(\eta)\cdot\bm\sigma,
\label{eq:Hk}
\end{equation}
where $k=|\bm k|$ is the comoving momentum and
\begin{gather}
\omega_k=\sqrt{k^2+M^2},\qquad \theta_k=\arctan\frac{M}{k},\nonumber\\
\hat{\bm d}_k=(\cos\theta_k,0,\sin\theta_k).
\label{eq:theta}
\end{gather}
The eigenvalues of $H_k$ are $\mp\omega_k$. For $k>0$ and $M>0$ the direction $\hat{\bm d}_k$ lies in the first quadrant of the $x$-$z$ plane. Its angle with the momentum axis increases during expansion and decreases during contraction.

At the initial time $\eta_i$ we choose the instantaneous vacuum, with the lower level occupied for each mode. We first assume that the scale factor attains a constant value $a_f$ at $\eta_f$. Denoting the eigenstates of the final Hamiltonian $H_k^f$ by $|g_k\rangle$ and $|e_k\rangle$, we write the state at $\eta_f$ as
\begin{equation}
|\psi_k\rangle=\alpha_k|g_k\rangle+\beta_k|e_k\rangle,\qquad p_k=|\beta_k|^2,
\label{eq:state}
\end{equation}
where $|\alpha_k|^2+|\beta_k|^2=1$. Here $p_k$ denotes the pair occupation in the final basis \cite{Parker1971}. For asymptotically static spacetimes the corresponding coefficients are understood as in- and out-state amplitudes.

\subsection{Loschmidt echo and critical times}

We now evolve the state (\ref{eq:state}) for a further conformal time $\tau$ with $H_k^f$. Its overlap with the state at $\eta_f$ is given by
\begin{equation}
\mathcal G_k(\tau)=\langle\psi_k|\ee^{-\ii H_k^f\tau}|\psi_k\rangle
=\ee^{\ii\omega_k^f\tau}\left[(1-p_k)+p_k\,\ee^{-2\ii\omega_k^f\tau}\right],
\label{eq:Gk}
\end{equation}
and the echo $\mathcal L_k=|\mathcal G_k|^2$ is
\begin{equation}
\mathcal L_k(\tau)=1-4p_k(1-p_k)\sin^2(\omega_k^f\tau).
\label{eq:Lk}
\end{equation}
The return rate per unit comoving volume is
\begin{equation}
g(\tau)=-\mathcal C_d\int_0^\infty\dd k\,k^{d-1}\ln\mathcal L_k(\tau),
\label{eq:g}
\end{equation}
with $\mathcal C_1=1/\pi$ and $\mathcal C_3=1/\pi^2$, where both helicities are included in the latter case. Initially we impose an upper momentum cutoff. The cutoff can be removed in Eq.~(\ref{eq:g}) if the large-$k$ tail is integrable. The regularity of the resulting function of time requires separate consideration (see Sec.~\ref{sec:disc}).

The two terms within brackets in Eq.~(\ref{eq:Gk}) can cancel only if their moduli agree. Thus a real-time zero requires a momentum $k^*$ satisfying
\begin{equation}
p_{k^*}=\frac12,
\label{eq:half}
\end{equation}
The relative phase is an odd multiple of $\pi$ at the times
\begin{equation}
\tau_n^*=\frac{\pi}{\omega_{k^*}^f}\left(n+\frac12\right),\qquad n=0,1,2,\dots
\label{eq:tau}
\end{equation}
For the Hamiltonian (\ref{eq:Hk}) the zero-momentum eigenstates are independent of time. Since $M$ remains positive, $p_0=0$. Moreover, $p_k$ tends to zero for large $k$ for the finite histories considered here.

Continuity of the occupation then implies
\begin{equation}
\exists\, k^*,\tau^*>0:\ \mathcal G_{k^*}(\tau^*)=0
\quad\Longleftrightarrow\quad \max_k p_k\geq\tfrac12 .
\label{eq:iff}
\end{equation}
If the maximum exceeds one half, there are at least two crossings. At the limiting value the two momenta may coalesce, and the occupation merely touches one half. This distinction is important for the behavior of the return rate \cite{Xu2026}. Equation~(\ref{eq:iff}) locates the boundary at which real zeros first occur. Below we show how simple crossings give rise to DQPTs at finite momentum.

\subsection{Dynamical topological order parameter}

Subtracting the dynamical phase from the phase of the Loschmidt amplitude, one obtains the Pancharatnam geometric phase \cite{Budich2016}
\begin{equation}
\phi_k^G(\tau)=\arg\left[(1-p_k)+p_k\ee^{-2\ii\omega_k^f\tau}\right]+2p_k\,\omega_k^f\tau,
\end{equation}
and the dynamical topological order parameter is
\begin{equation}
N_w(\tau)=\frac{1}{2\pi}\int_0^\infty\dd k\,\frac{\partial\phi_k^G(\tau)}{\partial k}.
\label{eq:Nw}
\end{equation}
For $p_0=0$ and $k p_k\to0$ as $k\to\infty$, the geometric phase is zero modulo $2\pi$ at both ends of the integration interval. Following the phase continuously as a function of $k$ thus yields an integer $N_w$ away from the critical times. A simple zero contributes $\sgn(\partial_k p_k)|_{k^*}$ to the change of $N_w$. The contributions of the two ends of an interval with $p_k>1/2$ have opposite signs.

\subsection{Cusps of the return rate}

In higher-dimensional two-band models the Fisher zeros may cover areas in the complex-time plane \cite{Vajna2015,Schmitt2015}. In the present case isotropy implies that all modes on the sphere $|\bm k|=k^*$ have the same occupation and frequency. The singularity can therefore be obtained from the radial integral in Eq.~(\ref{eq:g}). Let us first consider a simple crossing, $p'=\partial_k p_k|_{k^*}\ne0$. In the vicinity of $(k^*,\tau_n^*)$ we find
\begin{equation}
\mathcal L_k\simeq 4p'^2(k-k^*)^2+\left[\omega(\tau-\tau_n^*)+\omega'\tau_n^*(k-k^*)\right]^2,
\label{eq:expand}
\end{equation}
where $\omega=\omega_{k^*}^f$ and $\omega'=k^*/\omega$. Setting $A=4p'^2+(\omega'\tau_n^*)^2$ and completing the square in $k-k^*$, we obtain a shifted quadratic with width $2|p'|\omega|\tau-\tau_n^*|/A$. The integral of its logarithm contains a term equal to $2\pi$ times this width. Thus the difference of the right and left derivatives of $g$ is
\begin{equation}
\Delta\dot g=-\,\mathcal C_d\,(k^*)^{d-1}\,\frac{8\pi\,|p'|\,\omega}{4p'^2+(\omega'\tau_n^*)^2}.
\label{eq:jump}
\end{equation}
Consequently, a simple crossing gives rise to a linear cusp in both cases. In three spatial dimensions the contribution is weighted by the area of the critical sphere. For a fixed $k^*>0$ the discontinuity decreases as $(\tau_n^*)^{-2}$ for large $n$.

At a nondegenerate maximum with $p_{k^*}=1/2$, the leading occupation term in the echo is instead $[p''(k^*)]^2(k-k^*)^4$. Since $\omega'\ne0$, the zero of the phase term moves linearly in $\tau-\tau_n^*$. The width due to the occupation term is then of second order in this time difference. Hence the tangency gives neither the linear cusp of Eq.~(\ref{eq:jump}) nor a net winding step.

%======================================================================
\section{GEOMETRIC BOUND ON THE EXCITATION PROBABILITY}
\label{sec:bound}

\subsection{Statement and proof}

We first consider a two-level system with Hamiltonian $H(\eta)=\omega(\eta)\hat{\bm d}(\eta)\cdot\bm\sigma$, where $\omega>0$. As the Hamiltonian changes, the unit vector $\hat{\bm d}$ describes a curve on the unit sphere. We denote its length by
\begin{equation}
\Lambda=\int_{\eta_i}^{\eta_f}\dd\eta\left|\frac{\dd\hat{\bm d}}{\dd\eta}\right|
\label{eq:Lambda}
\end{equation}
and assume that the system is initially in the lower eigenstate. Then, for $\Lambda\leq\pi$, the probability of finding the system in the upper eigenstate at $\eta_f$ satisfies
\begin{equation}
p\le\sin^2\frac{\Lambda}{2}.
\label{eq:bound}
\end{equation}

This is the two-level version of the bound derived in Ref.~\cite{Suzuki2020}. In the present case the time integral of the energy uncertainty of the counterdiabatic Hamiltonian in the adiabatic state reduces to $\Lambda/2$.

To see the origin of this result, let $\bm n$ denote the Bloch vector of the evolving state and $\varphi$ its angle with the instantaneous ground-state direction $-\hat{\bm d}$. Thus $\cos\varphi=-\bm n\cdot\hat{\bm d}$, $p=\sin^2(\varphi/2)$ and $\varphi(\eta_i)=0$. Since $\dot{\bm n}=2\omega\hat{\bm d}\times\bm n$, we obtain
\begin{equation}
\frac{\dd}{\dd\eta}\left(\bm n\cdot\hat{\bm d}\right)=\bm n\cdot\frac{\dd\hat{\bm d}}{\dd\eta}.
\end{equation}
Only the component of $\bm n$ perpendicular to $\hat{\bm d}$ contributes on the right-hand side. Its length is $\sin\varphi$. Taking the derivative of $\cos\varphi$ therefore yields
\begin{equation}
|\dot\varphi|\le\left|\frac{\dd\hat{\bm d}}{\dd\eta}\right|.
\label{eq:rate}
\end{equation}
At $\varphi=0$ or $\pi$ the same estimate holds for the change in angular distance, since precession about $\hat{\bm d}$ leaves this distance unchanged. Integration gives $\varphi(\eta_f)\leq\Lambda$. Equation~(\ref{eq:bound}) now follows from the monotonicity of $\sin^2(\varphi/2)$ on $[0,\pi]$. For $\Lambda>\pi$ this argument gives only $p\leq1$.

The length $\Lambda$ equals twice the Fubini-Study length of the curve of instantaneous ground states \cite{Provost1980,Anandan1990}. In particular, the same upper bound applies when a given curve is traversed more slowly. The actual occupation may then be much smaller, as expected from the adiabatic approximation \cite{Jansen2007}. Here it is the path length that is constrained, whereas other speed limits give bounds on the evolution time \cite{Deffner2017}.

Combining Eqs.~(\ref{eq:half}) and (\ref{eq:bound}), we obtain the necessary condition
\begin{equation}
\sup_k\Lambda_k\geq\frac{\pi}{2}.
\label{eq:cond}
\end{equation}
For a sudden change one takes the angle between the initial and final directions. One thus recovers the condition that $\hat{\bm d}_k^i\cdot\hat{\bm d}_k^f$ be nonpositive for some $k$ \cite{Vajna2015,Haque2026}. For a succession of changes the angles must be added, including those associated with a reversal of direction.

For the Dirac modes $|\dd\hat{\bm d}_k/\dd\eta|=|\dot\theta_k|$ and
\begin{equation}
\Lambda_k=\int\dd\eta\,\frac{k\,|\dot M|}{k^2+M^2}.
\label{eq:LambdaDirac}
\end{equation}
The integral in Eq.~(\ref{eq:LambdaDirac}) also occurs in Parker's estimate of the pair creation amplitude \cite{Parker2025}, $|\beta_k|\leq\sinh(\Lambda_k/2)$. Related hyperbolic bounds arise in scattering theory \cite{Visser1999}. The estimate $p_k\leq(\Lambda_k/2)^2$ follows from the nonadiabatic transition bound of Ref.~\cite{Hatomura2020}. At $\Lambda_k=\pi/2$ these two estimates yield upper bounds of about $0.75$ and $0.62$, respectively. The trigonometric bound gives precisely $1/2$.

\subsection{Histories with several stages}

\begin{figure}[t]
\includegraphics[width=0.98\columnwidth]{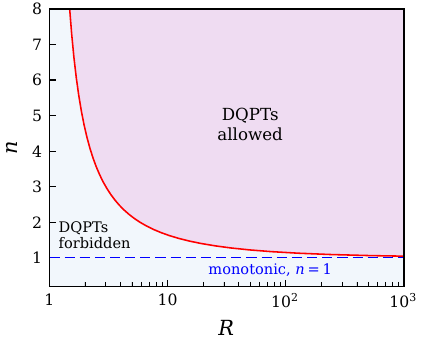}
\caption{Geometric bound for $n$ monotonic stages with scale factor ratio $R$. The solid curve gives $R_n$ of Eq.~(\ref{eq:Rn}). The dashed line corresponds to a single stage.}
\label{fig:geo}
\end{figure}

Let the scale factor vary between $a_{\min}$ and $a_{\max}$ in $n$ successive monotonic stages and let $R=a_{\max}/a_{\min}$. For a complete traversal of this interval the change in the direction of the Hamiltonian is
\begin{equation}
\Delta\theta_k=\arctan\frac{m a_{\max}}{k}-\arctan\frac{m a_{\min}}{k},
\label{eq:dtheta}
\end{equation}
which is largest at $k=\kappa_0\equiv m\sqrt{a_{\min}a_{\max}}$, where
\begin{equation}
\max_k\Delta\theta_k=\arcsin\frac{R-1}{R+1}.
\label{eq:dthetamax}
\end{equation}
Consequently $\Lambda_k=n\Delta\theta_k$ for $n$ complete traversals, whereas $\Lambda_k\leq n\Delta\theta_k$ if some of the stages cover only part of the interval. In either case Eq.~(\ref{eq:cond}) requires $R\geq R_n$, where for $n\geq2$
\begin{equation}
R_n=\tan^2\left[\frac{\pi(n+1)}{4n}\right].
\label{eq:Rn}
\end{equation}
In Fig.~\ref{fig:geo} we exhibit this boundary as a function of $R$ and $n$. Only the integer values of $n$ have a physical meaning. For a single monotonic stage the boundary is reached only in the limit $R\to\infty$. For two and three stages we obtain $R_2=3+2\sqrt{2}$ and $R_3=3$, respectively. With increasing $n$ the lower bound approaches unity. To the right of the boundary the occurrence of a transition depends on the evolution during the individual stages.

The limiting values $R_n$ can be attained for the mode $k=\kappa_0$. Consider alternate sudden changes between the two extremal scale factors. Between two consecutive changes we keep the scale factor fixed for a time $\pi/(2\omega_{\kappa_0})$, evaluated in the respective static region. The Bloch vector then rotates by $\pi$ about the new axis. The following change increases $\varphi$ by a further $\Delta\theta_{\kappa_0}$. At $R=R_n$ this gives $\varphi=n\Delta\theta_{\kappa_0}=\pi/2$. Related piecewise constant protocols have been considered in the optimal control of a spin \cite{Boscain2006}.

To test Eq.~(\ref{eq:bound}) for paths containing several reversals, we considered $6000$ mass profiles at four momenta each (Appendix~\ref{app:num}). The test includes sign-changing masses and thus extends beyond the positive masses considered in the cosmological applications. Of the $24\,000$ cases, $16\,057$ satisfied $\Lambda_k\leq\pi$. In this subset the largest value of $p_k/\sin^2(\Lambda_k/2)$ was $0.82534$.

%======================================================================
\section{MONOTONIC EXPANSION}
\label{sec:mono}

\subsection{No-go theorem}

Let us now consider a free Dirac field of constant mass $m>0$ in the initial vacuum. During a monotonic expansion or contraction the angle $\theta_k$ changes in one direction only. For finite positive endpoint values of the scale factor we thus have $\Lambda_k=|\theta_k^f-\theta_k^i|=\Delta\theta_k<\pi/2$ for every $k>0$. It follows that
\begin{equation}
p_k\le\sin^2\frac{\Delta\theta_k}{2}<\frac12 .
\label{eq:nogo}
\end{equation}
Since $p_0=0$ as well, we arrive at the following result. \emph{A monotonic expansion or contraction cannot produce a real-time zero of the final Loschmidt amplitude at any finite momentum.} This excludes the corresponding DQPT for any rate of change of the scale factor. In particular, no adiabatic assumption has entered the proof.

For an expansion by a factor $R=a_f/a_i$, the maximal occupation for a given history is bounded by
\begin{equation}
\max_k p_k\leq p_{\rm geo}(R)\equiv\frac{(\sqrt R-1)^2}{2(R+1)}.
\label{eq:pmax}
\end{equation}
The bound follows from Eq.~(\ref{eq:dthetamax}) and is attained at $k=\kappa_0$ in the sudden limit. For every finite $R$, $p_{\rm geo}(R)$ is strictly smaller than one half. From Eq.~(\ref{eq:Lk}) we further obtain
\begin{equation}
\mathcal L_k(\tau)\ge\cos^2\Delta\theta_k\ge\frac{4R}{(R+1)^2},
\label{eq:Lbound}
\end{equation}
so that at finite $R$ the argument of the logarithm is bounded away from zero uniformly in momentum and time.

If a further stage of adiabatic expansion follows, the occupations in the instantaneous basis are conserved to adiabatic accuracy. In the overlap with the adiabatically transported reference state the phase $\omega_k^f\tau$ is then replaced by $\int_{\eta_f}^{\eta_f+\tau}\omega_k(\eta)\,\dd\eta$. The equal-occupation condition remains unchanged.

\subsection{Exact examples}

To illustrate the dependence on the expansion rate, we consider the scale factor
\begin{equation}
a(\eta)=a_i+\frac{a_f-a_i}{2}\left[1+\tanh(\rho\eta)\right],
\label{eq:tanh}
\end{equation}
where $\rho>0$ determines the duration of the expansion. The asymptotic values are $a_i$ and $a_f$. For this choice the mode functions can be expressed in terms of hypergeometric functions (see Appendix~\ref{app:tanh} and Refs.~\cite{Duncan1978,Fuentes2010}). Introducing $M_{i,f}=ma_{i,f}$, $\omega_{i,f}=(k^2+M_{i,f}^2)^{1/2}$, $\Delta M=M_f-M_i$ and $\Delta\omega=\omega_f-\omega_i$, we find
\begin{equation}
p_k=\frac{\sinh\left[\dfrac{\pi(\Delta M+\Delta\omega)}{2\rho}\right]\sinh\left[\dfrac{\pi(\Delta M-\Delta\omega)}{2\rho}\right]}{\sinh(\pi\omega_i/\rho)\,\sinh(\pi\omega_f/\rho)}.
\label{eq:ptanh}
\end{equation}
In the limit $\rho\to\infty$ the occupation tends to $\sin^2(\Delta\theta_k/2)$ for each fixed $k$.

\begin{figure*}[t]
\includegraphics[width=0.93\textwidth]{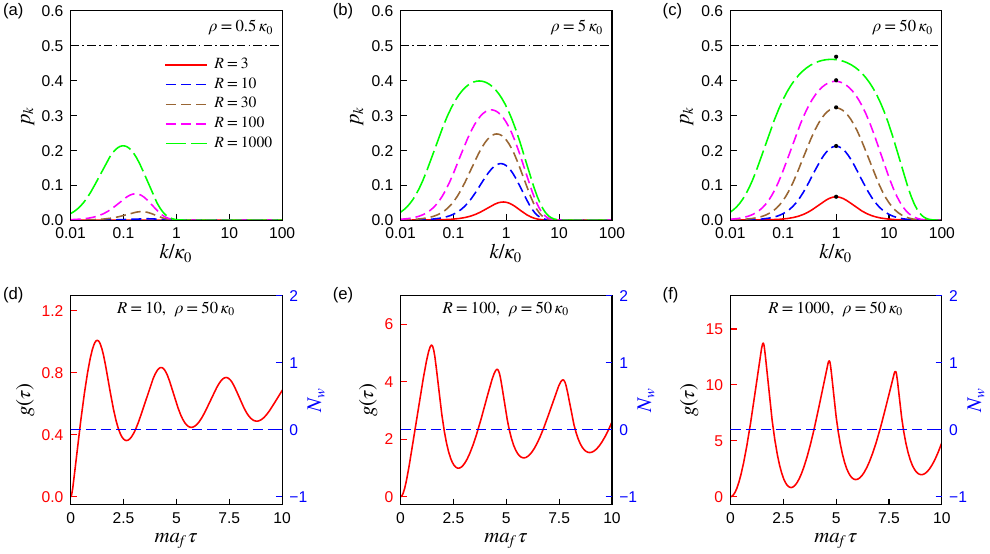}
\caption{Monotonic expansion. (a)--(c) Occupation $p_k$ versus $k/\kappa_0$ for the indicated rates $\rho$. The dots in (c) denote $p_{\rm geo}(R)$ of Eq.~(\ref{eq:pmax}). (d)--(f) Return rate in units of $\kappa_0$ (solid) and winding number $N_w$ (dashed) versus $ma_f\tau$ for $\rho=50\kappa_0$ and three values of $R$.}
\label{fig:mono}
\end{figure*}

In Figs.~\ref{fig:mono}(a)--\ref{fig:mono}(c) we show the momentum dependence of the occupation for five values of $R$, choosing $\kappa_0=m\sqrt{a_i a_f}$ as the momentum scale. For $\rho=0.5\kappa_0$ appreciable production is confined to small momenta. As $\rho$ increases, the maximum increases and shifts towards $k=\kappa_0$. For $\rho=50\kappa_0$ and $R=10$, $100$ and $1000$ we obtain maximal occupations of $0.212$, $0.398$ and $0.461$, respectively. The corresponding values of $p_{\rm geo}(R)$, indicated by dots in Fig.~\ref{fig:mono}(c), are $0.213$, $0.401$ and $0.468$.

The lower panels show the return rate in one spatial dimension for these three values of $R$. With increasing $R$ the first maximum becomes more pronounced. In particular, the curve for $R=1000$ has a rather narrow maximum, although the occupation is everywhere smaller than one half. The return rate is smooth for these profiles and $N_w$ vanishes throughout.

It is instructive to compare this result with de Sitter expansion, $a=-1/(H\eta)$. For a mode initially deep inside the horizon and evaluated in the late-time limit, one obtains \cite{FulgadoClaudio2023,BoonpanBloch2026}
\begin{equation}
p=\frac{1}{\ee^{2\pi m/H}+1}.
\label{eq:dS}
\end{equation}
Here the Hamiltonian direction turns through a limiting angle of $\pi/2$. The occupation remains below $1/2$ for every $m/H>0$. The limit $m/H\to0^+$ in Eq.~(\ref{eq:dS}) is taken after the late-time limit. For a strictly massless field the Hamiltonian in Eq.~(\ref{eq:Hk}) is time independent and there is no mixing. Equation~(\ref{eq:dS}) refers to a fixed mode in the asymptotic regime. It cannot be inserted as a momentum-independent spectrum in Eq.~(\ref{eq:g}) at finite time.

%======================================================================
\section{BOUNCES}
\label{sec:bounce}

Bouncing cosmologies provide a simple example of a reversal of the direction of evolution of the scale factor \cite{Novello2008,Battefeld2015,Brandenberger2017}. Particle production in the vicinity of a bounce has been investigated for various matter fields \cite{Quintin2014,Scardua2018,Boonpan2026}. For a symmetric bounce each direction $\hat{\bm d}_k$ retraces its path. The two parts of the evolution thus contribute equally to $\Lambda_k$, although the initial and final directions coincide. We now consider how the occupation depends on the behavior of the scale factor near its minimum.

\subsection{Smooth radiationlike bounce}

We first consider a symmetric bounce with scale factor
\begin{equation}
a(\eta)=\sqrt{a_b^2+(\eta/\eta_0)^2},
\label{eq:bounce}
\end{equation}
where $a_b>0$ is its minimal value. At large $|\eta|$ the scale factor increases linearly with $|\eta|$, as for a radiation-dominated universe. Introducing $\lambda=m/\eta_0$, $b=ma_b/\sqrt{\lambda}$ and $x=\sqrt{\lambda}\eta$, we obtain $M/\sqrt{\lambda}=\sqrt{b^2+x^2}$. The in- and out-regions are adiabatic. We determine the asymptotic occupation and ask whether it reaches one half. This test does not require the choice of a final static time.

Of particular interest is the limit $b\to0^+$. The limiting mode equation contains $M=\lambda|\eta|$ and consists of two half Landau-Zener passages related by time reversal \cite{Zener1932,Vitanov1996,Damski2006}. Although the mode equation has a well-defined limit, the scale factor vanishes at the origin for $b=0$. The limiting solution therefore serves as a reference for the regular geometries with $b>0$. As shown in Appendix~\ref{app:bounce}, the resulting occupation is
\begin{equation}
p_k=\left(1-\ee^{-\pi k^2/\lambda}\right)\sin^2\chi_k,
\label{eq:pbounce}
\end{equation}
with the phase
\begin{equation}
\chi_k=\frac{\pi}{4}-\arg\Gamma\!\left(1+\frac{\ii k^2}{4\lambda}\right)+\arg\Gamma\!\left(\frac12+\frac{\ii k^2}{4\lambda}\right).
\label{eq:chi}
\end{equation}
The phase decreases from $\pi/4$ to zero. Thus the two factors in Eq.~(\ref{eq:pbounce}) cannot simultaneously attain their largest values. In particular, the limiting occupation has a maximum of $0.265$ at $k/\sqrt{\lambda}=0.692$, well below one half.

\begin{figure*}[t]
\includegraphics[width=0.93\textwidth]{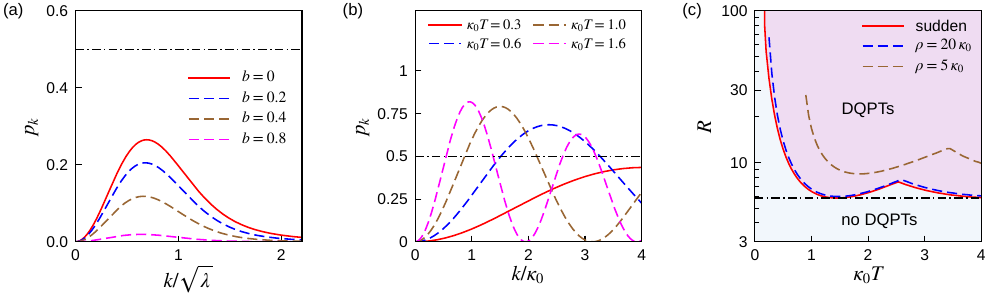}
\caption{(a) Occupation versus $k/\sqrt{\lambda}$ for the radiationlike bounce. The solid curve represents the limit $b\to0^+$. (b) Occupation versus $k/\kappa_0$ for the loitering bounce at $R=20$. (c) Boundary of the domain of DQPTs for sudden and smooth changes of the scale factor. The horizontal dash-dotted line gives $R_2$. The shaded regions refer to the sudden limit.}
\label{fig:bounce}
\end{figure*}

In Fig.~\ref{fig:bounce}(a) we compare the limiting curve with the numerical solutions for three nonvanishing values of $b$. As $b$ increases from $0.2$ to $0.4$ and $0.8$, the respective maxima decrease from $0.205$ to $0.118$ and $0.019$. In all three examples the scale factor covers an arbitrarily large range, yet no critical momentum occurs. The analytical result concerns the limiting profile, while the results for the regular bounces refer to the values of $b$ investigated.

\subsection{Loitering bounce}

Let us next allow the universe to remain at its minimal size for a time $T$. Quasistatic stages occur, for instance, in loitering and emergent cosmologies \cite{Sahni1992,Ellis2003}. Here the scale factor decreases from $a_0$ to $a_b=a_0/R$ and subsequently increases to $a_0$. In the sudden limit this yields a double quench (see also Ref.~\cite{Cheraghi2023}). Projecting the initial ground state onto the two intermediate eigenstates and evolving them for a conformal time $T$, we find
\begin{equation}
p_k=\sin^2(\Delta\theta_k)\,\sin^2(\omega_k^bT),\qquad \omega_k^b=\sqrt{k^2+m^2a_b^2}.
\label{eq:ploiter}
\end{equation}
The first factor depends on $R$ and $k/\kappa_0$, with $\kappa_0=m\sqrt{a_0a_b}$. The second factor accounts for the relative phase accumulated at the minimum. For $\omega_{\kappa_0}^bT=\pi/2$ we obtain
\begin{equation}
p_{\kappa_0}=\left(\frac{R-1}{R+1}\right)^2 .
\end{equation}
Thus the occupation touches one half at $R=R_2=3+2\sqrt{2}$ and $k=\kappa_0$. Both factors in Eq.~(\ref{eq:ploiter}) are stationary there. For $R>R_2$ and the same choice of phase the maximum exceeds one half, giving rise to an interval bounded by two critical momenta. The lower bound $R_2$ is therefore sharp. In three spatial dimensions we use the sudden changes to determine the occupation at finite momentum, keeping a regulator for integrated quantities.

In Fig.~\ref{fig:bounce}(b) we have fixed $R=20$ and varied the duration of the static stage. For $\kappa_0T=0.3$ the largest occupation is only $0.435$, despite the large value of $R$. For $\kappa_0T=0.6$ and $1.0$ a single interval with $p_k>1/2$ is present. For $\kappa_0T=1.6$ a second interval has appeared, yielding four critical momenta. The oscillations of $p_k$ reflect the momentum dependence of the phase $\omega_k^bT$.

Figure~\ref{fig:bounce}(c) shows the resulting domain in the $(\kappa_0T,R)$ plane. For sudden changes the first minimum of the boundary occurs at $\kappa_0T=(\pi/2)\sqrt{R_2/(R_2+1)}\simeq1.45$. Replacing the jumps by smooth steps of the form (\ref{eq:tanh}) shifts the minimum towards larger values of $R$. We find $R\simeq6.0$ for $\rho=20\kappa_0$ and $R\simeq8.4$ for $\rho=5\kappa_0$. The duration of the nearly static stage and the rate of the two changes thus both enter the location of the boundary.

%======================================================================
\section{OSCILLATING SCALE FACTOR}
\label{sec:osc}

\subsection{Onset after a finite number of cycles}

We now consider a sequence of contractions and expansions described by
\begin{equation}
a(\eta)=1+\varepsilon\cos(\Omega\eta),\qquad 0<\varepsilon<1,
\label{eq:cyc}
\end{equation}
for $0\leq\eta\leq2\pi N/\Omega$. Before and after this interval we set $a=1+\varepsilon$. This choice permits us to study the effect of successive oscillations \cite{Steinhardt2002,Ema2016} while keeping the initial and final Hamiltonians fixed as $N$ is varied. Each cycle consists of two monotonic stages with $R=(1+\varepsilon)/(1-\varepsilon)$. Inserting this ratio in Eq.~(\ref{eq:dthetamax}) gives $\max_k\Delta\theta_k=\arcsin\varepsilon$. Hence the number of cycles must satisfy
\begin{equation}
N\ge N_{\rm geo}=\frac{\pi}{4\arcsin\varepsilon}.
\label{eq:Ngeo}
\end{equation}

To evaluate the occupation we write the evolution operator for one period as $U_k=\exp(-\ii\alpha_k\hat{\bm u}_k\cdot\bm\sigma)$. Taking the off-diagonal matrix element of $U_k^N$ in the initial energy basis yields
\begin{equation}
p_k^{(N)}=p_k^{(1)}\,\frac{\sin^2(N\alpha_k)}{\sin^2\alpha_k}.
\label{eq:pN}
\end{equation}
At $\sin\alpha_k=0$ the ratio is understood by continuity and $U_k=\pm\mathbf{1}$ gives zero excitation. The dependence on $N$ results from interference between amplitudes acquired in successive cycles, as in Landau-Zener-St\"uckelberg interferometry \cite{Shevchenko2010,Ivakhnenko2023} and fermionic preheating \cite{Greene2000}.

\begin{figure*}[t]
\includegraphics[width=0.93\textwidth]{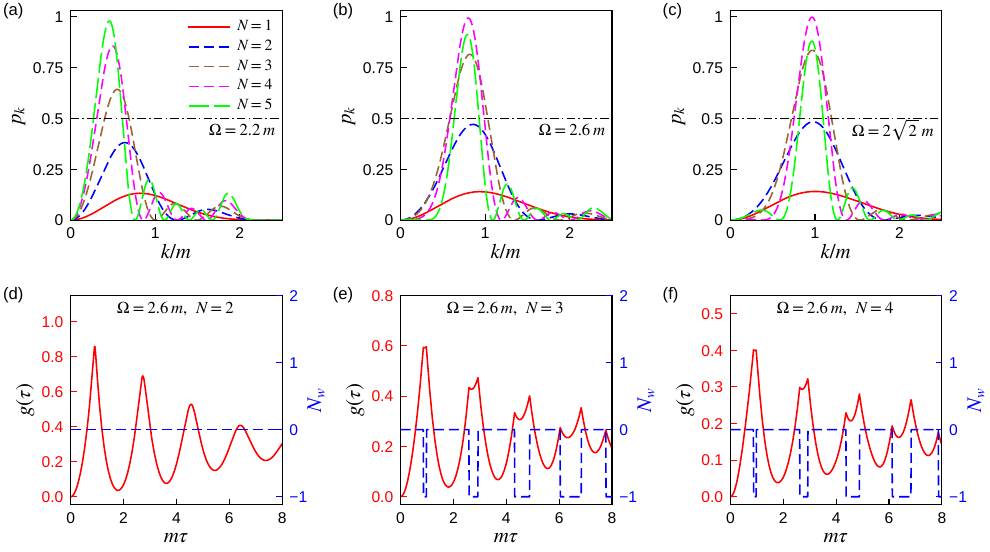}
\caption{Oscillating scale factor with $\varepsilon=0.5$. (a)--(c) Occupation after $N$ complete cycles for three frequencies $\Omega$. (d)--(f) Return rate in units of $m$ (solid) and winding number $N_w$ (dashed) in one spatial dimension after two, three and four cycles at $\Omega=2.6m$.}
\label{fig:osc}
\end{figure*}

In Figs.~\ref{fig:osc}(a)--\ref{fig:osc}(c) we show the occupation after one to five cycles for $\varepsilon=0.5$ and three frequencies. Equation~(\ref{eq:Ngeo}) gives $N_{\rm geo}=1.5$, so that the first possibility is $N=2$. For each of the frequencies shown, however, the maximal occupation first exceeds one half after three cycles. For instance, for $\Omega=2.6m$ the successive maxima for $N=1$ through $4$ are $0.140$, $0.471$, $0.816$ and $0.995$.

The effect of the third oscillation is seen particularly clearly by comparing Figs.~\ref{fig:osc}(d) and \ref{fig:osc}(e). After two cycles the return rate has a smooth first maximum and $N_w=0$. After three cycles the interval with $p_k>1/2$ extends from $k_-=0.581m$ to $k_+=1.032m$. The larger momentum has the larger final frequency and thus gives rise to the earlier cusp, at $m\tau=0.863$. Here $N_w$ decreases by one. At $m\tau=0.977$ the smaller momentum yields the second cusp and $N_w$ returns to zero. The separation of successive pairs increases over the time interval shown. A similar sequence is obtained after four cycles [Fig.~\ref{fig:osc}(f)].

For the first pair of cusps at $N=3$, Eq.~(\ref{eq:jump}) gives $\Delta\dot g/m^2=-1.60942$ and $-1.42424$ at $k_-$ and $k_+$, respectively, in one spatial dimension. In three spatial dimensions we obtain $\Delta\dot g/m^4=-0.17293$ and $-0.48252$. Thus the cusp at the smaller momentum is more pronounced in one spatial dimension, whereas the factor $(k^*)^2$ gives greater weight to the larger momentum in three dimensions. We also determined the jumps directly from the return rate. In the respective units the four values agree with Eq.~(\ref{eq:jump}) to within $4\times10^{-6}$ (Appendix~\ref{app:num}).

\subsection{Resonance estimate and dynamical phase diagram}

For small amplitudes we can estimate the number of oscillations required for the first transition. At the one-quantum resonance the unperturbed pair energy satisfies $2\omega_{k_r}=\Omega$, where $\omega_k=\sqrt{k^2+m^2}$. Thus $k_r=(\Omega^2/4-m^2)^{1/2}$ for $\Omega>2m$. The transverse matrix element of the perturbation $\varepsilon m\cos(\Omega\eta)\sigma_z$ contains the factor $k_r/\omega_{k_r}$. Retaining the resonant term in the rotating-wave approximation, we obtain
\begin{equation}
p_{k_r}^{(N)}\simeq\sin^2\!\left(\frac{2\pi N\varepsilon\,m\,k_r}{\Omega^2}\right),
\label{eq:rwa}
\end{equation}
and hence the first occurrence of equal populations is expected after approximately
\begin{equation}
N_c\simeq\frac{\Omega^2}{8\,\varepsilon\,m\,k_r}
\label{eq:Nc}
\end{equation}
cycles. This number is smallest at $\Omega=2\sqrt2\,m$, where $k_r=m$ and
\begin{equation}
N_c\simeq\frac1\varepsilon .
\label{eq:Ncmin}
\end{equation}
The geometric lower bound in Eq.~(\ref{eq:Ngeo}) behaves as $\pi/(4\varepsilon)$ for $\varepsilon\ll1$. The ratio of the two estimates thus tends to $4/\pi$. The same factor relates the fundamental Fourier amplitudes of a square wave and a sinusoid of equal peak amplitude.

\begin{figure}[t]
\includegraphics[width=0.98\columnwidth]{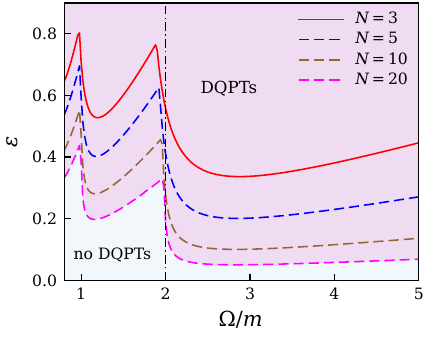}
\caption{Critical amplitude versus modulation frequency for a transition within $N$ cycles. The shaded region indicates transitions within 20 cycles. The vertical dash-dotted line indicates the one-quantum threshold $\Omega=2m$.}
\label{fig:phase}
\end{figure}

Equation~(\ref{eq:Ncmin}) estimates the time to reach equal populations in units of the period. In Fig.~\ref{fig:phase} we sample the state only after complete cycles. The distinction becomes important close to a threshold. For instance, at $\Omega=2\sqrt{2}\,m$ and $\varepsilon=0.5107$ the maximal occupation after two cycles is $0.49993$. It rises to $0.85310$ after the third cycle. Thus the first crossing occurs after three complete cycles, although $1/\varepsilon\simeq1.96$.

In Fig.~\ref{fig:phase} we exhibit the lower boundary of the domain in which a transition occurs within $N$ cycles. For $\Omega>2m$ the curves possess a broad minimum in the vicinity of $\Omega=2\sqrt2\,m$. For $N=3$, $5$, $10$ and $20$ the minimal amplitudes on this branch are $0.336$, $0.201$, $0.100$ and $0.050$, respectively, in good agreement with Eq.~(\ref{eq:Ncmin}). For $\Omega<2m$ a single quantum of the modulation has insufficient energy to create a pair. The second minimum, above $\Omega=m$, corresponds to the two-quantum resonance. A further branch is visible at smaller frequencies.

%======================================================================
\section{DISCUSSION}
\label{sec:disc}

\subsection{Restrictions on the expansion history}

The occupation of an individual mode already places a restriction on the evolution of the scale factor. If $p_k$ exceeds one half for some $k$, the scale factor must have varied nonmonotonically, provided the field is free, its mass is constant and the initial state is the vacuum. If, in addition, the number of monotonic stages is known, Eq.~(\ref{eq:Rn}) gives a lower bound on the ratio of the extremal scale factors. The example in Fig.~\ref{fig:bounce}(a) illustrates why small occupations, on the other hand, do not allow one to infer a monotonic evolution.

If the fermion mass varies with time, these considerations apply to $M(\eta)=m(\eta)a(\eta)$. A positive monotonic product still excludes a critical mode. An effective mass generated by an oscillating scalar field can change sign \cite{Greene1999,Peloso2000}. For opposite signs at the two endpoints the zero-momentum state then occupies the upper final level, since both components evolve independently at $k=0$. Thus $p_0=1$ and continuity implies at least one intermediate momentum with $p_k=1/2$, as in a passage through a gap closing \cite{Heyl2018}.

\subsection{Behavior at large momenta}

In interpreting a cusp of the return rate it is important to distinguish a zero at finite momentum from a contribution due to the ultraviolet behavior of the spectrum. With a finite cutoff, Eq.~(\ref{eq:Lbound}) ensures regularity for monotonic expansion. When the cutoff is removed, a sufficient condition for a continuous first derivative away from finite-momentum zeros is $\int_K^\infty k^d p_k\,\dd k<\infty$ for some $K>0$. This follows by differentiating Eq.~(\ref{eq:g}) and bounding the large-$k$ integrand by a constant times $k^d p_k$.

For example, let $M$ increase linearly with slope $v$ during $0<\eta<T$ and be constant outside this interval. The leading mixing amplitude at large $k$ is, up to a phase, $(v/2k)\int_0^T\exp(2\ii k\eta)\,\dd\eta$. Thus
\[
p_k=\frac{v^2}{4k^4}\sin^2(kT)+O(k^{-5}).
\]
In three spatial dimensions the rate is finite. Its leading tail, however, contains the integral
\[
\frac{v^2}{\pi^2}\int_K^\infty
\frac{\sin^2(kT)\sin^2(k\tau)}{k^2}\,\dd k .
\]
Extending the lower limit to zero adds a smooth function and gives $v^2\min(T,\tau)/(4\pi)$ for $\tau\geq0$. The change of slope at $\tau=T$ is due to switching the expansion rate discontinuously. It has no associated critical mode or winding step. Throughout this work we exclude such switching effects from the definition of a DQPT. For the smooth interpolation (\ref{eq:tanh}) at finite $\rho$ the tail decreases exponentially. For the finite train (\ref{eq:cyc}) the first derivative vanishes at both endpoints, giving $p_k=O(k^{-6})$ at fixed $N$.

\subsection{Relation to Floquet DQPTs}

In studies of Floquet DQPTs the return amplitude is generally evaluated during the periodic evolution \cite{Yang2019,Zamani2020,Jafari2021,Jafari2022}. Here each point in Fig.~\ref{fig:phase} refers to a preparation of finite duration. The return amplitude is evaluated subsequently with the static Hamiltonian. For example, the times of the two cusps in Fig.~\ref{fig:osc}(e) are determined by the final mode energies, whereas the number of cycles required for their appearance depends on the evolution during the modulation.

The geometrical argument of Sec.~\ref{sec:bound} also applies to Hermitian two-band lattice Hamiltonians. The relevant quantity is the total length traced by each Hamiltonian direction. Repeated traversals of a short arc contribute repeatedly to this length, as illustrated by Eq.~(\ref{eq:Ngeo}). The derivation assumes unitary evolution and does not apply directly to a biorthogonal return amplitude \cite{Jing2024,Jafari2026}.

\subsection{Possible experimental tests}

A direct measurement of a cosmological vacuum overlap is beyond present observational possibilities. In a cold-atom realization, however, the role of the time-dependent mass can be taken over by a Raman detuning \cite{FulgadoClaudio2023}. A related possibility is provided by Dirac materials \cite{TolosaSimeon2024}. Tunable two-band systems \cite{Jotzu2014} and momentum-resolved state tomography \cite{Flaschner2017} allow one to address the occupation of the upper band. For the loitering case, varying the waiting time at fixed $R$ would separate the phase dependence from the envelope in Eq.~(\ref{eq:ploiter}). A comparison of the resulting maxima for different switching rates would test the approach to $R_2$ shown in Fig.~\ref{fig:bounce}(c).

\subsection{Limitations}

We have considered a prescribed background, neglecting the backreaction of the fermions. Moreover, in the oscillating case the mean scale factor has been kept constant. A simultaneous expansion changes the physical momenta and the phases accumulated during successive oscillations \cite{Greene2000}. The estimate (\ref{eq:Ncmin}) need not apply in this case. The initial vacuum is also essential. For an initially excited pure mode making an angle $\varphi_i$ with the ground-state direction, the same argument yields only $\varphi_f\leq\varphi_i+\Lambda_k$.

%======================================================================
\section{SUMMARY AND CONCLUSION}
\label{sec:concl}

We have investigated how the expansion history of a spatially flat FLRW universe affects the occurrence of dynamical quantum phase transitions in a massive Dirac field. In particular, we have considered the state obtained from the initial vacuum after the scale factor has attained a constant final value. A zero of the return amplitude requires equal occupations of the two levels of a mode. For a simple crossing the corresponding critical momenta give rise to cusps of the return rate and to integer changes of the winding number. Owing to isotropy the cusps remain linear in three spatial dimensions.

For a monotonic expansion the direction of the Hamiltonian of each mode traverses an arc of length smaller than $\pi/2$. The resulting upper bound on the occupation excludes a real-time zero at finite momentum. Increasing the rate of expansion can bring the occupation close to the bound, as seen for the smooth interpolation between two static regions. The bound itself depends only on the ratio of the two scale factors.

More generally, we have obtained a lower bound on the ratio of the largest to the smallest scale factor in terms of the number of monotonic stages of the evolution. As seen from Eq.~(\ref{eq:Rn}), this bound decreases with increasing number of stages and approaches unity in the limit of many oscillations. We have also shown that the bound can be attained by a suitable sequence of sudden changes separated by intervals of constant scale factor.

Of particular interest is the case where the universe contracts and subsequently expands to its original size. For a single such excursion the ratio of the maximal and minimal scale factors must be at least $3+2\sqrt2$ for the occupation to reach one half. We have shown that this value can be attained when the universe remains at its minimal size for an appropriate time between two sudden changes. At the limiting ratio the two critical momenta coincide. With a further increase of the ratio they separate, provided the phase is chosen accordingly. For the radiationlike bounces investigated here no such pair occurs, despite the large change of the scale factor.

When the scale factor oscillates, even a small amplitude can suffice if the phase relation is maintained over sufficiently many cycles. We have determined the corresponding boundaries in the frequency-amplitude plane. In the small-amplitude limit the first resonance requires approximately $1/\varepsilon$ cycles at $\Omega=2\sqrt{2}\,m$.

Our results also allow us to draw conclusions about the expansion history from the final fermion spectrum. If the occupation of a mode exceeds one half, the scale factor must have undergone at least one reversal during its evolution, provided that the Dirac field is free, its mass is constant, and the initial state is the vacuum. The converse does not hold, as illustrated by the radiation-like bounces considered here. The fermion spectrum thus retains information about the evolution of the cosmological background.

It would be of interest to extend these investigations to anisotropic spacetimes. Modes with the same magnitude of the comoving momentum could then acquire different occupations, lifting the degeneracy of the critical sphere. A further question concerns the influence of interactions on the two critical momenta near the onset of a transition. The methods employed for interacting fields in expanding spacetimes \cite{FulgadoClaudio2025,Budd2026} provide a possible approach to this problem.

%======================================================================

\section*{Acknowledgments}
S.M. and B.A. gratefully acknowledge support from Grant FL--10425067111 of the Agency of Innovative Developments of Uzbekistan.

\section*{DATA AVAILABILITY}

The numerical data underlying the figures are available from the author upon reasonable request.

%======================================================================
\appendix

\section{EXACT SOLUTION FOR THE SMOOTH EXPANSION}
\label{app:tanh}

Write the mode spinor as $(u,v)^T$. From Eq.~(\ref{eq:Hk}),
\begin{equation}
\ii\dot u=Mu+kv,\qquad \ii\dot v=ku-Mv,
\label{eq:first}
\end{equation}
and elimination of $v$ gives
\begin{equation}
\ddot u+\left(k^2+M^2+\ii\dot M\right)u=0.
\label{eq:second}
\end{equation}
For the scale factor (\ref{eq:tanh}) we set $z=[1+\tanh(\rho\eta)]/2$, so that $M=M_i+\Delta M z$ and $\dot z=2\rho z(1-z)$. We choose the incoming lower level, whose phase is $\exp(\ii\omega_i\eta)$. With $s=\ii\omega_i/(2\rho)$, $t=-\ii\omega_f/(2\rho)$ and $D=\Delta M/(2\rho)$ the upper spinor component takes the form
\begin{equation}
u=u_i z^s(1-z)^t\,{}_2F_1(a_h,b_h;c_h;z),
\end{equation}
where $|u_i|^2=(\omega_i-M_i)/(2\omega_i)$ and
\begin{equation}
\begin{split}
a_h&=s+t-\ii D,\qquad b_h=1+s+t+\ii D,\\
c_h&=1+2s .
\end{split}
\end{equation}
Indeed, substitution in Eq.~(\ref{eq:second}) gives the hypergeometric equation with these parameters. Since $c_h-a_h-b_h=-2t$, the term proportional to $(1-z)^{-t}$ in the continuation to $z=1$ has the phase of the final upper level. Dividing its coefficient by the upper component of the normalized final positive-energy spinor yields, up to a phase,
\begin{equation}
\beta_k=\sqrt{\frac{(\omega_i-M_i)\omega_f}
{(\omega_f+M_f)\omega_i}}\,
\frac{\Gamma(c_h)\Gamma(a_h+b_h-c_h)}
{\Gamma(a_h)\Gamma(b_h)} .
\end{equation}
Using $|\Gamma(1+\ii x)|^2=\pi x/\sinh(\pi x)$ and the recurrence relation of the gamma function, we obtain Eq.~(\ref{eq:ptanh}) for $k>0$. The zero mode follows by continuity. For $\rho\to\infty$ we find
\begin{equation}
p_k\to\frac{(\Delta M)^2-(\Delta\omega)^2}{4\omega_i\omega_f}
=\frac12\left(1-\frac{k^2+M_iM_f}{\omega_i\omega_f}\right),
\end{equation}
in agreement with the squared overlap of the initial lower and final upper eigenstates, $\sin^2(\Delta\theta_k/2)$. We checked Eq.~(\ref{eq:ptanh}) by integrating Eq.~(\ref{eq:first}) over $|\rho\eta|\leq20$. In common frequency units we chose $(M_i,M_f,\rho)=(1,4,1)$, $(1,10,5)$, $(3,0.3,4)$ and $(2,6,50)$, each at $k/\sqrt{M_iM_f}=0.05$, $0.3$, $0.9$, $1.4$ and $3.3$. The largest absolute difference in $p_k$ was below $3\times10^{-14}$.

\section{RADIATIONLIKE BOUNCE}
\label{app:bounce}

In the limit $b\to0^+$ the Hamiltonian $H_k=k\sigma_x+\lambda|\eta|\sigma_z$ is real and even in $\eta$. Let $\psi_0=(u,v)^T$ denote the spinor at $\eta=0$ obtained by evolving the incoming ground state. Complex conjugation and reversal of $\eta$ show that $\psi_0^*$ evolves into the outgoing ground state. Thus the survival probability is $|\langle\psi_0^*|\psi_0\rangle|^2=1-n_y^2$, where $\bm n$ is the Bloch vector of $\psi_0$. Consequently,
\begin{equation}
p_k=n_y^2 .
\label{eq:ny}
\end{equation}

On the incoming half line we introduce $\zeta=-\sqrt{2\lambda}\,\ee^{\ii\pi/4}\eta$ and $\delta=k^2/(2\lambda)$. Up to a common normalization the components are $v=D_{-\ii\delta}(\zeta)$ and $u=-\sqrt\delta\,\ee^{\ii\pi/4}D_{-\ii\delta-1}(\zeta)$, where $D_\nu$ is a parabolic cylinder function. Evaluating them at zero with $D_\nu(0)=2^{\nu/2}\sqrt\pi/\Gamma[(1-\nu)/2]$, we obtain
\begin{equation}
\left|\frac{u}{v}\right|^2=\tanh\frac{\pi\delta}{2},\qquad
n_z^2=\ee^{-2\pi\delta}.
\label{eq:nz}
\end{equation}
The relative phase of the two components, up to an overall sign convention, is $3\pi/4+\Phi(\delta/2)$, with
\begin{equation}
\Phi(y)=\arg\Gamma(1+\ii y)-\arg\Gamma\!\left(\tfrac12+\ii y\right).
\end{equation}
Since $n_y^2=(1-n_z^2)\sin^2(3\pi/4+\Phi)=(1-n_z^2)\sin^2(\pi/4-\Phi)$, Eqs.~(\ref{eq:ny}) and (\ref{eq:nz}) give Eqs.~(\ref{eq:pbounce}) and (\ref{eq:chi}).

To establish the range of $\chi_k$ we choose the branch of $\Phi$ continuous from $\Phi(0)=0$. The integral representation of the digamma function gives
\begin{equation}
\Phi'(y)=\int_0^\infty\dd t\,\frac{\cos(yt)}{\ee^{t/2}+1}.
\label{eq:phiprime}
\end{equation}
For $f(t)=1/(\ee^{t/2}+1)$, integration by parts twice gives $y^2\Phi'(y)=\int_0^\infty f''(t)[1-\cos(yt)]\,\dd t>0$ for $y>0$. The large-$y$ expansion of the ratio $\Gamma(1+\ii y)/\Gamma(1/2+\ii y)$ yields $\Phi(\infty)=\pi/4$. Hence $0<\chi_k\leq\pi/4$, and Eq.~(\ref{eq:pbounce}) implies $p_k\leq(1-\ee^{-\pi k^2/\lambda})/2<1/2$ at finite $k$.

\section{NUMERICAL PROCEDURE}
\label{app:num}

We integrate the mode equations using the fourth-order
Magnus expansion \cite{Blanes2009},
\begin{equation}
\begin{aligned}
 U_h&=\exp\left\{\frac{h}{2}(A_-+A_+)
 -\frac{\sqrt{3}h^2}{12}[A_-,A_+]\right\},\\
 A_\pm&=-\ii H_k\left(\eta+
 h\left[\frac12\pm\frac{\sqrt{3}}6\right]\right).
\end{aligned}
\end{equation}
For the individual curves we impose $h\omega_k\leq0.05$.

For the finite-rate bounce in Fig.~\ref{fig:bounce}(c)
we employ
\begin{equation}
\begin{aligned}
 a(\eta)&=a_0-(a_0-a_b)
 \left[S(\eta+T/2)-S(\eta-T/2)\right],\\
 S(x)&=\frac{1+\tanh(\rho x)}{2}.
\end{aligned}
\end{equation}
The minimum scale factor is
\begin{equation}
 a_{\min}=a_0-(a_0-a_b)\tanh(\rho T/2).
\end{equation}

The critical amplitudes in Fig.~\ref{fig:phase} are
determined from the smallest positive root of
\begin{equation}
 \max_{1\leq j\leq N}\max_{k\geq0}
 p_k^{(j)}(\varepsilon,\Omega)=\frac12.
\end{equation}
For the convergence tests we choose $\kappa_0T=1.5$ with $\rho/\kappa_0=5$ and $20$ in Fig.~\ref{fig:bounce}(c), and $\Omega=2\sqrt{2}\,m$ with $N=3$, $5$, $10$ and $20$ in Fig.~\ref{fig:phase}. Doubling the momentum and time resolutions from
$(800,400)$ to $(1600,800)$ changes the selected
critical values by less than $4\times10^{-6}$ in $R$
and $6\times10^{-6}$ in $\varepsilon$.

For the independent verification of Eq.~(\ref{eq:jump})
we use second-order one-sided differences,
\begin{equation}
\begin{aligned}
 \Delta\dot g={}&\frac{1}{2\delta\tau}
 \big[-6g(\tau^*)\\
 &+4g(\tau^*+\delta\tau)
 +4g(\tau^*-\delta\tau)\\
 &-g(\tau^*+2\delta\tau)
 -g(\tau^*-2\delta\tau)\big]
 +O(\delta\tau^2).
\end{aligned}
\end{equation}
We choose $m\delta\tau=10^{-3}$ and refine the
momentum grid logarithmically around $k_\pm$.

For the numerical test of Eq.~(\ref{eq:bound})
we consider
\begin{equation}
\begin{aligned}
 \frac{M}{\mu}&=1+c_0+
 \sum_{j=1}^{6}\frac{c_j}{j}\sin(jx),\\
 x&=\mu\eta,\qquad 0\leq x\leq2\pi,\\
 \frac{k}{\mu}&\in\{0.25,0.5,1,2\}.
\end{aligned}
\end{equation}
The coefficients are sampled uniformly on $[-1,1)$
using the NumPy PCG64 generator with seed $42$.
Increasing the number of time steps from $512$ to
$1024$ changes the occupations by less than
$2.1\times10^{-8}$.

% Keep the final references together in the two-column layout.
\linespread{0.95}\selectfont
\bibliography{references}

@article{Heyl2013,
  author = {Heyl, Markus and Polkovnikov, Anatoli and Kehrein, Stefan K.},
  title = {Dynamical quantum phase transitions in the transverse-field {Ising} model},
  journal = {Phys. Rev. Lett.},
  volume = {110},
  pages = {135704},
  year = {2013},
  doi = {10.1103/physrevlett.110.135704}
}

@article{Heyl2018,
  author = {Heyl, Markus},
  title = {Dynamical quantum phase transitions: A review},
  journal = {Rep. Prog. Phys.},
  volume = {81},
  pages = {054001},
  year = {2018},
  doi = {10.1088/1361-6633/aaaf9a}
}

@article{Heyl2015,
  author = {Heyl, Markus},
  title = {Scaling and universality at dynamical quantum phase transitions},
  journal = {Phys. Rev. Lett.},
  volume = {115},
  pages = {140602},
  year = {2015},
  doi = {10.1103/physrevlett.115.140602}
}

@article{Karrasch2013,
  author = {Karrasch, Christoph and Schuricht, Dirk},
  title = {Dynamical phase transitions after quenches in nonintegrable models},
  journal = {Phys. Rev. B},
  volume = {87},
  pages = {195104},
  year = {2013},
  doi = {10.1103/physrevb.87.195104}
}

@article{Andraschko2014,
  author = {Andraschko, F. and Sirker, Jesko},
  title = {Dynamical quantum phase transitions and the {Loschmidt} echo: A transfer matrix approach},
  journal = {Phys. Rev. B},
  volume = {89},
  pages = {125120},
  year = {2014},
  doi = {10.1103/physrevb.89.125120}
}

@article{Vajna2014,
  author = {Vajna, Szabolcs and D{\'{o}}ra, Bal{\'{a}}zs},
  title = {Disentangling dynamical phase transitions from equilibrium phase transitions},
  journal = {Phys. Rev. B},
  volume = {89},
  pages = {161105},
  year = {2014},
  doi = {10.1103/physrevb.89.161105}
}

@article{Vajna2015,
  author = {Vajna, Szabolcs and D{\'{o}}ra, Bal{\'{a}}zs},
  title = {Topological classification of dynamical phase transitions},
  journal = {Phys. Rev. B},
  volume = {91},
  pages = {155127},
  year = {2015},
  doi = {10.1103/physrevb.91.155127}
}

@article{Budich2016,
  author = {Budich, Jan Carl and Heyl, Markus},
  title = {Dynamical topological order parameters far from equilibrium},
  journal = {Phys. Rev. B},
  volume = {93},
  pages = {085416},
  year = {2016},
  doi = {10.1103/physrevb.93.085416}
}

@article{Huang2016,
  author = {Huang, Zhoushen and Balatsky, Alexander V.},
  title = {Dynamical quantum phase transitions: Role of topological nodes in wave function overlaps},
  journal = {Phys. Rev. Lett.},
  volume = {117},
  pages = {086802},
  year = {2016},
  doi = {10.1103/physrevlett.117.086802}
}

@article{Jafari2019,
  author = {Jafari, R.},
  title = {Dynamical quantum phase transition and quasi particle excitation},
  journal = {Sci. Rep.},
  volume = {9},
  pages = {2871},
  year = {2019},
  doi = {10.1038/s41598-019-39595-3}
}

@article{Sharma2016,
  author = {Sharma, Shraddha and Divakaran, Uma and Polkovnikov, Anatoli and Dutta, Amit},
  title = {Slow quenches in a quantum {Ising} chain: Dynamical phase transitions and topology},
  journal = {Phys. Rev. B},
  volume = {93},
  pages = {144306},
  year = {2016},
  doi = {10.1103/physrevb.93.144306}
}

@article{Divakaran2016,
  author = {Divakaran, Uma and Sharma, Shraddha and Dutta, Amit},
  title = {Tuning the presence of dynamical phase transitions in a generalized {$XY$} spin chain},
  journal = {Phys. Rev. E},
  volume = {93},
  pages = {052133},
  year = {2016},
  doi = {10.1103/physreve.93.052133}
}

@article{Puskarov2016,
  author = {Pu{\v{s}}karov, Tatjana and Schuricht, Dirk},
  title = {Time evolution during and after finite-time quantum quenches in the transverse-field {Ising} chain},
  journal = {SciPost Phys.},
  volume = {1},
  pages = {003},
  year = {2016},
  doi = {10.21468/scipostphys.1.1.003}
}

@article{Zamani2024,
  author = {Zamani, Sara and Naji, Jalil and Jafari, R. and Langari, Abdollah},
  title = {Scaling and universality at ramped quench dynamical quantum phase transitions},
  journal = {J. Phys.: Condens. Matter},
  volume = {36},
  pages = {355401},
  year = {2024},
  doi = {10.1088/1361-648x/ad4df9}
}

@article{Schmitt2015,
  author = {Schmitt, Markus and Kehrein, Stefan K.},
  title = {Dynamical quantum phase transitions in the {Kitaev} honeycomb model},
  journal = {Phys. Rev. B},
  volume = {92},
  pages = {075114},
  year = {2015},
  doi = {10.1103/physrevb.92.075114}
}

@article{Bhattacharya2017,
  author = {Bhattacharya, Utso and Dutta, Amit},
  title = {Emergent topology and dynamical quantum phase transitions in two-dimensional closed quantum systems},
  journal = {Phys. Rev. B},
  volume = {96},
  pages = {014302},
  year = {2017},
  doi = {10.1103/physrevb.96.014302}
}

@article{Zhang2025,
  author = {Zhang, Xiang and Hu, Liangdong and Li, Fuxiang},
  title = {Universal scaling in {Loschmidt} echo across quantum phase transitions under nonadiabatic dynamics},
  journal = {Phys. Rev. B},
  volume = {112},
  pages = {024310},
  year = {2025},
  doi = {10.1103/lq1s-wx4d}
}

@article{Jafari2026,
  author = {Jafari, R. and Akbari, Alireza and Mardonov, Sh. and Yavartanoo, H.},
  title = {Dynamical quantum phase transitions in a {pseudo-Hermitian} {Hamiltonian}: The imbalanced-pairing {Kitaev} model},
  journal = {Phys. Rev. Res.},
  volume = {8},
  pages = {043186},
  year = {2026},
  doi = {10.1103/dm4x-2f56}
}

@article{Yavartanoo2026,
  author = {Yavartanoo, Hossein and Jafari, R. and Akbari, Alireza},
  title = {Critical-Mode detachment and {Fisher}-zero escape near an exceptional endpoint in the driven imbalanced-pairing {Kitaev} chain},
  journal = {Phys. Rev. B},
  volume = {114},
  pages = {254307},
  year = {2026},
  doi = {10.1103/nyhk-5zsq}
}

@article{Jing2024,
  author = {Jing, Yecheng and Dong, Jianjun and Zhang, Yuyu and Hu, Zi-Xiang},
  title = {Biorthogonal dynamical quantum phase transitions in {non-Hermitian} systems},
  journal = {Phys. Rev. Lett.},
  volume = {132},
  pages = {220402},
  year = {2024},
  doi = {10.1103/physrevlett.132.220402}
}

@article{Haque2026,
  author = {Haque, Taisanul},
  title = {Exact criteria for ground-state overlap dominance and dynamical quantum phase transitions},
  journal = {Phys. Rev. E},
  volume = {114},
  pages = {L042103},
  year = {2026},
  doi = {10.1103/gxlb-k4cp}
}

@article{Zhang2026,
  author = {Zhang, Xiang and Li, Fuxiang},
  title = {Fate of dynamical quantum phase transitions from sudden to slow quench limit},
  journal = {Phys. Rev. B},
  volume = {114},
  pages = {014320},
  doi = {10.1103/32c2-z9hf},
  year = {2026}
}

@article{Yang2019,
  author = {Yang, Kai and Zhou, Longwen and Ma, Wenchao and Kong, Xi and Wang, Pengfei and Qin, Xi and Rong, Xing and Wang, Ya and Shi, Fazhan and Gong, Jiangbin and Du, Jiangfeng},
  title = {{Floquet} dynamical quantum phase transitions},
  journal = {Phys. Rev. B},
  volume = {100},
  pages = {085308},
  year = {2019},
  doi = {10.1103/physrevb.100.085308}
}

@article{Zamani2020,
  author = {Zamani, Sara and Jafari, R. and Langari, Abdollah},
  title = {{Floquet} dynamical quantum phase transition in the extended {$XY$} model: Nonadiabatic to adiabatic topological transition},
  journal = {Phys. Rev. B},
  volume = {102},
  pages = {144306},
  year = {2020},
  doi = {10.1103/physrevb.102.144306}
}

@article{Jafari2021,
  author = {Jafari, R. and Akbari, Alireza},
  title = {{Floquet} dynamical phase transition and entanglement spectrum},
  journal = {Phys. Rev. A},
  volume = {103},
  pages = {012204},
  year = {2021},
  doi = {10.1103/physreva.103.012204}
}

@article{Jafari2022,
  author = {Jafari, R. and Akbari, Alireza and Mishra, Utkarsh and Johannesson, Henrik},
  title = {{Floquet} dynamical quantum phase transitions under synchronized periodic driving},
  journal = {Phys. Rev. B},
  volume = {105},
  pages = {094311},
  year = {2022},
  doi = {10.1103/physrevb.105.094311}
}

@article{Jurcevic2017,
  author = {Jurcevic, Petar and Shen, Heng and Hauke, Philipp and Maier, Christine and Brydges, Tiff and Hempel, Cornelius and Lanyon, B. P. and Heyl, Markus and Blatt, Rainer and Roos, Christian F.},
  title = {Direct observation of dynamical quantum phase transitions in an interacting many-body system},
  journal = {Phys. Rev. Lett.},
  volume = {119},
  pages = {080501},
  year = {2017},
  doi = {10.1103/physrevlett.119.080501}
}

@article{Flaschner2017,
  author = {Fl{\"{a}}schner, N. and Vogel, D. and Tarnowski, M. and Rem, B. S. and L{\"{u}}hmann, D.-S. and Heyl, M. and Budich, J. C. and Mathey, L. and Sengstock, K. and Weitenberg, C.},
  title = {Observation of dynamical vortices after quenches in a system with topology},
  journal = {Nat. Phys.},
  volume = {14},
  pages = {265},
  year = {2018},
  doi = {10.1038/s41567-017-0013-8}
}

@article{Zhang2017,
  author = {Zhang, J. and Pagano, Guido and Hess, Paul and Kyprianidis, Antonis and Becker, Patrick and Kaplan, Harvey B. and Gorshkov, Alexey Vyacheslavovich and Gong, Zhexuan and Monroe, Christopher R.},
  title = {Observation of a many-body dynamical phase transition with a 53-qubit quantum simulator},
  journal = {Nature},
  volume = {551},
  pages = {601},
  year = {2017},
  doi = {10.1038/nature24654}
}

@article{Guo2019,
  author = {Guo, Xue-Yi and Yang, Chao and Zeng, Yu and Peng, Yi and Li, He-Kang and Deng, Hui and Jin, Yi-Rong and Chen, Shu and Zheng, Dongning and Fan, Heng},
  title = {Observation of a dynamical quantum phase transition by a superconducting qubit simulation},
  journal = {Phys. Rev. Appl.},
  volume = {11},
  pages = {044080},
  year = {2019},
  doi = {10.1103/physrevapplied.11.044080}
}

@article{Wang2019,
  author = {Wang, Kunkun and Qiu, Xingze and Xiao, Lei and Zhan, Xiang and Bian, Zhihao and Yi, Wei and Xue, Peng},
  title = {Simulating dynamic quantum phase transitions in photonic quantum walks},
  journal = {Phys. Rev. Lett.},
  volume = {122},
  pages = {020501},
  year = {2019},
  doi = {10.1103/physrevlett.122.020501}
}

@article{Nie2020,
  author = {Nie, Xinfang and Wei, Bo-Bo and Chen, Xi and Zhang, Ze and Zhao, Xiuzhu and Qiu, Chu-Dan and Tian, Yu Peng and Ji, Yunlan and Xin, Tao and Lu, Dawei and Li, Jun},
  title = {Experimental observation of equilibrium and dynamical quantum phase transitions via out-of-time-ordered correlators},
  journal = {Phys. Rev. Lett.},
  volume = {124},
  pages = {250601},
  year = {2020},
  doi = {10.1103/physrevlett.124.250601}
}

@article{Zache2019,
  author = {Zache, Torsten V. and Mueller, Niklas and Schneider, Jacques and Jendrzejewski, Fred and Berges, J{\"{u}}rgen and Hauke, Philipp},
  title = {Dynamical topological transitions in the massive {Schwinger} model with a {$\theta$} term},
  journal = {Phys. Rev. Lett.},
  volume = {122},
  pages = {050403},
  year = {2019},
  doi = {10.1103/physrevlett.122.050403}
}

@article{Huang2019,
  author = {Huang, Yi-Ping and Banerjee, Debasish and Heyl, Markus},
  title = {Dynamical quantum phase transitions in {U(1)} quantum link models},
  journal = {Phys. Rev. Lett.},
  volume = {122},
  pages = {250401},
  year = {2019},
  doi = {10.1103/physrevlett.122.250401}
}

@article{Mueller2023,
  author = {Mueller, Niklas and Carolan, Joseph and Connelly, Andrew and Davoudi, Zohreh and Dumitrescu, Eugene F. and Yeter Aydeniz, K{\"{u}}bra},
  title = {Quantum computation of dynamical quantum phase transitions and entanglement tomography in a lattice gauge theory},
  journal = {PRX Quantum},
  volume = {4},
  pages = {030323},
  year = {2023},
  doi = {10.1103/prxquantum.4.030323}
}

@article{Pomarico2026,
  author = {Pomarico, Domenico and Dell'Anna, Federico and Cioli, Riccardo and Pascazio, Saverio and Pepe, Francesco V. and Facchi, Paolo and Ercolessi, Elisa},
  title = {Digital {Rydberg} simulation of dynamical quantum phase transitions in the {Schwinger} model},
  journal = {Phys. Rev. Res.},
  volume = {8},
  pages = {013177},
  year = {2026},
  doi = {10.1103/b233-qtvm}
}

@article{Parker1968,
  author = {Parker, L.},
  title = {Particle creation in expanding universes},
  journal = {Phys. Rev. Lett.},
  volume = {21},
  pages = {562},
  year = {1968},
  doi = {10.1103/physrevlett.21.562}
}

@article{Parker1969,
  author = {Parker, Leonard},
  title = {Quantized fields and particle creation in expanding universes. {I}},
  journal = {Phys. Rev.},
  volume = {183},
  pages = {1057},
  year = {1969},
  doi = {10.1103/physrev.183.1057}
}

@article{Parker1971,
  author = {Parker, Leonard},
  title = {Quantized fields and particle creation in expanding universes. {II}},
  journal = {Phys. Rev. D},
  volume = {3},
  pages = {346},
  year = {1971},
  doi = {10.1103/physrevd.3.346}
}

@phdthesis{Parker2025,
  author = {Parker, Leonard},
  title = {The Creation of Particles in an Expanding Universe},
  school = {Harvard University},
  year = {1966},
  note = {arXiv:2507.05372}
}

@book{Birrell1982,
  author = {Birrell, N. D. and Davies, Paul C. W.},
  title = {Quantum Fields in Curved Space},
  publisher = {Cambridge University Press},
  address = {Cambridge, England},
  year = {1982},
  doi = {10.1017/cbo9780511622632}
}

@book{Parker2009,
  author = {Parker, Leonard and Toms, David J.},
  title = {Quantum Field Theory in Curved Spacetime},
  publisher = {Cambridge University Press},
  address = {Cambridge, England},
  year = {2009},
  doi = {10.1017/cbo9780511813924}
}

@article{Ford2021,
  author = {Ford, Lawrence H.},
  title = {Cosmological particle production: A review},
  journal = {Rep. Prog. Phys.},
  volume = {84},
  pages = {116901},
  year = {2021},
  doi = {10.1088/1361-6633/ac1b23}
}

@article{Kolb2024,
  author = {Kolb, Edward W. and Long, Andrew J.},
  title = {Cosmological gravitational particle production and its implications for cosmological relics},
  journal = {Rev. Mod. Phys.},
  volume = {96},
  pages = {045005},
  year = {2024},
  doi = {10.1103/revmodphys.96.045005}
}

@article{Duncan1978,
  author = {Duncan, Anthony},
  title = {Explicit dimensional renormalization of quantum field theory in curved space-time},
  journal = {Phys. Rev. D},
  volume = {17},
  pages = {964},
  year = {1978},
  doi = {10.1103/physrevd.17.964}
}

@article{Fuentes2010,
  author = {Fuentes, Ivette and Mann, Robert B. and Mart{\'{\i}}n-Mart{\'{\i}}nez, Eduardo and Moradi, Shahpoor},
  title = {Entanglement of {Dirac} fields in an expanding spacetime},
  journal = {Phys. Rev. D},
  volume = {82},
  pages = {045030},
  year = {2010},
  doi = {10.1103/physrevd.82.045030}
}

@article{Chung2012,
  author = {Chung, Daniel J. H. and Everett, Lisa L. and Yoo, Hojin and Zhou, Peng},
  title = {Gravitational fermion production in inflationary cosmology},
  journal = {Phys. Lett. B},
  volume = {712},
  pages = {147},
  year = {2012},
  doi = {10.1016/j.physletb.2012.04.066}
}

@article{Greene1999,
  author = {Greene, Patrick B. and Kofman, Lev A.},
  title = {Preheating of fermions},
  journal = {Phys. Lett. B},
  volume = {448},
  pages = {6},
  year = {1999},
  doi = {10.1016/s0370-2693(99)00020-9}
}

@article{Greene2000,
  author = {Greene, Patrick B. and Kofman, Lev A.},
  title = {Theory of fermionic preheating},
  journal = {Phys. Rev. D},
  volume = {62},
  pages = {123516},
  year = {2000},
  doi = {10.1103/physrevd.62.123516}
}

@article{Giudice1999,
  author = {Giudice, Gian Francesco and Riotto, Antonio Walter and Tkachev, Igor I. and Peloso, Marco},
  title = {Production of massive fermions at preheating and leptogenesis},
  journal = {J. High Energy Phys.},
  volume = {1999},
  number = {08},
  pages = {014},
  year = {1999},
  doi = {10.1088/1126-6708/1999/08/014}
}

@article{Peloso2000,
  author = {Peloso, Marco and Sorbo, Lorenzo},
  title = {Preheating of massive fermions after inflation: Analytical results},
  journal = {J. High Energy Phys.},
  volume = {2000},
  number = {05},
  pages = {016},
  year = {2000},
  doi = {10.1088/1126-6708/2000/05/016}
}

@article{Berges2011,
  author = {Berges, J{\"{u}}rgen and Gelfand, Daniil and Pruschke, Jens},
  title = {Quantum theory of fermion production after inflation},
  journal = {Phys. Rev. Lett.},
  volume = {107},
  pages = {061301},
  year = {2011},
  doi = {10.1103/physrevlett.107.061301}
}

@article{Ema2016,
  author = {Ema, Yohei and Jinno, Ryusuke and Mukaida, Kyohei and Nakayama, Kazunori},
  title = {Gravitational particle production in oscillating backgrounds and its cosmological implications},
  journal = {Phys. Rev. D},
  volume = {94},
  pages = {063517},
  year = {2016},
  doi = {10.1103/physrevd.94.063517}
}

@article{Adshead2015,
  author = {Adshead, Peter and Sfakianakis, Evangelos I.},
  title = {Fermion production during and after axion inflation},
  journal = {J. Cosmol. Astropart. Phys.},
  volume = {2015},
  number = {11},
  pages = {021},
  year = {2015},
  doi = {10.1088/1475-7516/2015/11/021}
}

@article{Scardua2018,
  author = {Scardua, Arthur C. and Guimar{\~{a}}es, Luiz Filipe and Pinto-Neto, Nelson and Vicente, Gustavo S.},
  title = {Fermion production in bouncing cosmologies},
  journal = {Phys. Rev. D},
  volume = {98},
  pages = {083505},
  year = {2018},
  doi = {10.1103/physrevd.98.083505}
}

@article{Quintin2014,
  author = {Quintin, Jerome and Cai, Yi-Fu and Brandenberger, Robert H.},
  title = {Matter creation in a nonsingular bouncing cosmology},
  journal = {Phys. Rev. D},
  volume = {90},
  pages = {063507},
  year = {2014},
  doi = {10.1103/physrevd.90.063507}
}

@article{Battefeld2015,
  author = {Battefeld, Diana and Peter, Patrick},
  title = {A critical review of classical bouncing cosmologies},
  journal = {Phys. Rep.},
  volume = {571},
  pages = {1},
  year = {2015},
  doi = {10.1016/j.physrep.2014.12.004}
}

@article{Novello2008,
  author = {Novello, Mario and Bergliaffa, Santiago Esteban Perez},
  title = {Bouncing cosmologies},
  journal = {Phys. Rep.},
  volume = {463},
  pages = {127},
  year = {2008},
  doi = {10.1016/j.physrep.2008.04.006}
}

@article{Brandenberger2017,
  author = {Brandenberger, Robert H. and Peter, Patrick},
  title = {Bouncing cosmologies: Progress and problems},
  journal = {Found. Phys.},
  volume = {47},
  pages = {797},
  year = {2017},
  doi = {10.1007/s10701-016-0057-0}
}

@article{Steinhardt2002,
  author = {Steinhardt, Paul Joseph and Turok, Neil},
  title = {Cosmic evolution in a cyclic universe},
  journal = {Phys. Rev. D},
  volume = {65},
  pages = {126003},
  year = {2002},
  doi = {10.1103/physrevd.65.126003}
}

@article{Sahni1992,
  author = {Sahni, Varun and Feldman, Hume A. and Stebbins, Albert J.},
  title = {Loitering universe},
  journal = {Astrophys. J.},
  volume = {385},
  pages = {1},
  year = {1992},
  doi = {10.1086/170910}
}

@article{Ellis2003,
  author = {Ellis, George and Maartens, Roy},
  title = {The emergent universe: Inflationary cosmology with no singularity},
  journal = {Class. Quantum Grav.},
  volume = {21},
  pages = {223},
  year = {2004},
  doi = {10.1088/0264-9381/21/1/015}
}

@article{Boonpan2026,
  author = {Boonpan, Samak},
  title = {Quantum circuit complexity as a measure of particle creation in bouncing cosmologies},
  journal = {Phys. Lett. B},
  volume = {878},
  pages = {140565},
  year = {2026},
  doi = {10.1016/j.physletb.2026.140565}
}

@article{FulgadoClaudio2023,
  author = {Fulgado-Claudio, Carlos and Vel{\'{a}}zquez, Jos{\'{e}} M. S{\'{a}}nchez and Bermudez, Alejandro},
  title = {Fermion production at the boundary of an expanding universe: A cold-atom gravitational analogue},
  journal = {Quantum},
  volume = {7},
  pages = {1042},
  year = {2023},
  doi = {10.22331/q-2023-06-21-1042}
}

@article{FulgadoClaudio2025,
  author = {Fulgado-Claudio, Carlos and Sala, Pablo and Gonz{\'{a}}lez-Cuadra, Daniel and Bermudez, Alejandro},
  title = {Interacting {Dirac} fields in an expanding universe: Dynamical condensates and particle production},
  journal = {Phys. Rev. D},
  volume = {112},
  pages = {125004},
  year = {2025},
  doi = {10.1103/bwjw-vb5b}
}

@article{TolosaSimeon2024,
  author = {Tolosa-Sime{\'{o}}n, Mireia and Scherer, Michael M. and Floerchinger, Stefan},
  title = {Analog of cosmological particle production in {Dirac} materials},
  journal = {Phys. Rev. B},
  volume = {110},
  pages = {085421},
  year = {2024},
  doi = {10.1103/physrevb.110.085421}
}

@article{Gong2025,
  author = {Gong, Jia-Qi and Yang, Ji-Chong},
  title = {Digit quantum simulation of a fermion field in an expanding universe},
  journal = {Phys. Rev. D},
  volume = {112},
  pages = {096020},
  year = {2025},
  doi = {10.1103/btfs-m58w}
}

@article{Ikeda2026,
  author = {Ikeda, Kazuki and Oz, Yaron},
  title = {Quantum information dynamics of {QED$_2$} in expanding de {Sitter} universe},
  journal = {J. High Energy Phys.},
  volume = {2026},
  number = {07},
  pages = {197},
  year = {2026},
  doi = {10.1007/jhep07(2026)197}
}

@article{Budd2026,
  author = {Budd, Evan and Florio, Adrien and Frenklakh, David and Mukherjee, Swagato},
  title = {Quantum dynamics of cosmological particle production: Interacting quantum field theories with matrix product states},
  journal = {J. High Energy Phys.},
  volume = {2026},
  number = {04},
  pages = {183},
  year = {2026},
  doi = {10.1007/jhep04(2026)183}
}

@article{Viermann2022,
  author = {Viermann, Celia and Sparn, Marius and Liebster, Nikolas and Hans, Maurus and Kath, Elinor and Parra-L{\'{o}}pez, {\'{A}}lvaro and Tolosa-Sime{\'{o}}n, Mireia and S{\'{a}}nchez-Kuntz, Natalia and Haas, Tobias and Strobel, Helmut and Floerchinger, Stefan and Oberthaler, Markus K.},
  title = {Quantum field simulator for dynamics in curved spacetime},
  journal = {Nature},
  volume = {611},
  pages = {260},
  year = {2022},
  doi = {10.1038/s41586-022-05313-9}
}

@article{Steinhauer2022,
  author = {Steinhauer, Jeff and Abuzarli, Murad and Aladjidi, Tangui and Bienaim{\'{e}}, Tom and Piekarski, Clara and Liu, Wei and Giacobino, Elisabeth and Bramati, Alberto and Glorieux, Quentin},
  title = {Analogue cosmological particle creation in an ultracold quantum fluid of light},
  journal = {Nat. Commun.},
  volume = {13},
  pages = {2890},
  year = {2022},
  doi = {10.1038/s41467-022-30603-1}
}

@article{Eckel2018,
  author = {Eckel, Stephen P. and Kumar, Avinash and Jacobson, Ted and Spielman, Ian B. and Campbell, Gretchen K.},
  title = {A rapidly expanding {Bose-Einstein} condensate: An expanding universe in the lab},
  journal = {Phys. Rev. X},
  volume = {8},
  pages = {021021},
  year = {2018},
  doi = {10.1103/physrevx.8.021021}
}

@article{Jotzu2014,
  author = {Jotzu, Gregor and Messer, Michael and Desbuquois, R{\'{e}}mi and Lebrat, Martin and Uehlinger, Thomas and Greif, Daniel and Esslinger, Tilman},
  title = {Experimental realization of the topological {Haldane} model with ultracold fermions},
  journal = {Nature},
  volume = {515},
  pages = {237},
  year = {2014},
  doi = {10.1038/nature13915}
}

@article{Zener1932,
  author = {Zener, Clarence},
  title = {Non-Adiabatic crossing of energy levels},
  journal = {Proc. R. Soc. London, Ser. A},
  volume = {137},
  pages = {696},
  year = {1932},
  doi = {10.1098/rspa.1932.0165}
}

@article{Shevchenko2010,
  author = {Shevchenko, S. N. and Ashhab, Sahel and Nori, Franco},
  title = {{Landau--Zener--St{\"{u}}ckelberg} interferometry},
  journal = {Phys. Rep.},
  volume = {492},
  pages = {1},
  year = {2010},
  doi = {10.1016/j.physrep.2010.03.002}
}

@article{Ivakhnenko2023,
  author = {Ivakhnenko, Oleh V. and Shevchenko, S. N. and Nori, Franco},
  title = {Nonadiabatic {Landau--Zener--St{\"{u}}ckelberg--Majorana} transitions, dynamics, and interference},
  journal = {Phys. Rep.},
  volume = {995},
  pages = {1},
  year = {2023},
  doi = {10.1016/j.physrep.2022.10.002}
}

@article{Damski2006,
  author = {Damski, Bogdan and Zurek, Wojciech Hubert},
  title = {Adiabatic-Impulse approximation for avoided level crossings: From phase-transition dynamics to {Landau-Zener} evolutions and back again},
  journal = {Phys. Rev. A},
  volume = {73},
  pages = {063405},
  year = {2006},
  doi = {10.1103/physreva.73.063405}
}

@article{Vitanov1996,
  author = {Vitanov, Nikolay V. and Garraway, B. M.},
  title = {{Landau-Zener} model: Effects of finite coupling duration},
  journal = {Phys. Rev. A},
  volume = {53},
  pages = {4288},
  year = {1996},
  doi = {10.1103/physreva.53.4288}
}

@article{Anandan1990,
  author = {Anandan, Jeeva S. and Aharonov, Yakir},
  title = {Geometry of quantum evolution},
  journal = {Phys. Rev. Lett.},
  volume = {65},
  pages = {1697},
  year = {1990},
  doi = {10.1103/physrevlett.65.1697}
}

@article{Deffner2017,
  author = {Deffner, Sebastian and Campbell, Steve},
  title = {Quantum speed limits: From {Heisenberg's} uncertainty principle to optimal quantum control},
  journal = {J. Phys. A: Math. Theor.},
  volume = {50},
  pages = {453001},
  year = {2017},
  doi = {10.1088/1751-8121/aa86c6}
}

@article{Provost1980,
  author = {Provost, Jean-Pierre and Vall{\'{e}}e, G{\'{e}}rard},
  title = {Riemannian structure on manifolds of quantum states},
  journal = {Commun. Math. Phys.},
  volume = {76},
  pages = {289},
  year = {1980},
  doi = {10.1007/bf02193559}
}

@article{Jansen2007,
  author = {Jansen, Sabine and Ruskai, Mary Beth and Seiler, Ruedi},
  title = {Bounds for the adiabatic approximation with applications to quantum computation},
  journal = {J. Math. Phys.},
  volume = {48},
  pages = {102111},
  year = {2007},
  doi = {10.1063/1.2798382}
}

@article{Visser1999,
  author = {Visser, Matt},
  title = {Some general bounds for one-dimensional scattering},
  journal = {Phys. Rev. A},
  volume = {59},
  pages = {427},
  year = {1999},
  doi = {10.1103/physreva.59.427}
}

@article{Boscain2006,
  author = {Boscain, Ugo V. and Mason, Paolo},
  title = {Time minimal trajectories for a spin 1/2 particle in a magnetic field},
  journal = {J. Math. Phys.},
  volume = {47},
  pages = {062101},
  year = {2006},
  doi = {10.1063/1.2203236}
}

@article{Blanes2009,
  author = {Blanes, Sergio and Casas, Fernando and Oteo, Jos{\'{e}} {\'{A}}ngel and Ros, J},
  title = {The {Magnus} expansion and some of its applications},
  journal = {Phys. Rep.},
  volume = {470},
  pages = {151},
  year = {2009},
  doi = {10.1016/j.physrep.2008.11.001}
}

@article{Suzuki2020,
  author = {Suzuki, Keisuke and Takahashi, Kazutaka},
  title = {Performance evaluation of adiabatic quantum computation via quantum speed limits and possible applications to many-body systems},
  journal = {Phys. Rev. Res.},
  volume = {2},
  pages = {032016},
  year = {2020},
  doi = {10.1103/physrevresearch.2.032016}
}

@article{Hatomura2020,
  author = {Hatomura, Takuya and Kato, Go},
  title = {Bounds for nonadiabatic transitions},
  journal = {Phys. Rev. A},
  volume = {102},
  pages = {012216},
  year = {2020},
  doi = {10.1103/physreva.102.012216}
}

@article{BoonpanBloch2026,
  author = {Boonpan, Samak},
  title = {Fermionic particle creation in curved spacetime: Physical {Bloch}-vector dynamics and exact de {Sitter} scaling},
  journal = {Ann. Phys. (N.Y.)},
  volume = {495},
  pages = {170733},
  year = {2026},
  doi = {10.1016/j.aop.2026.170733}
}

@article{Cheraghi2023,
  author = {Cheraghi, Hadi and Sedlmayr, Nicholas},
  title = {Dynamical quantum phase transitions following double quenches: Persistence of the initial state vs dynamical phases},
  journal = {New J. Phys.},
  volume = {25},
  pages = {103035},
  year = {2023},
  doi = {10.1088/1367-2630/ad016e}
}

@article{Xu2026,
  author = {Xu, Bao-Ming},
  title = {Topological classification of dynamical quantum phase transitions in the {1D} {$XY$} model via critical mode analysis},
  journal = {New J. Phys.},
  volume = {28},
  pages = {054505},
  year = {2026},
  doi = {10.1088/1367-2630/ae635c}
}

\end{document}